\documentclass[aps,pra,reprint,superscriptaddress,nofootinbib,floatfix]{revtex4-2}
\usepackage{amsmath,amssymb}
\usepackage{enumitem}
\setlist{itemsep=1pt,parsep=0pt,topsep=2pt,partopsep=0pt}
\usepackage{graphicx}
\usepackage{xcolor}
\usepackage{tikz}
\usetikzlibrary{arrows.meta}
\usepackage{pgfplots}
\pgfplotsset{compat=1.15}
\usepackage[colorlinks=true,allcolors=blue!55!black]{hyperref}

\newcommand{\pone}{\bar p_1}
\newcommand{\ptwo}{\bar p_2}
\newcommand{\pmeas}{\bar p_{\mathrm m}}

\newcommand{\sdev}{\mathrm{sd}}

\newcommand{\Cov}{\mathrm{Cov}}
\begin{document}

\title{Hierarchical learning of device noise from syndrome data}

\author{Manav Seksaria}
\email[Corresponding author: ]{manavs@ee.iitm.ac.in}
\affiliation{Department of Electrical Engineering, Indian Institute of Technology Madras, Chennai, India}
\author{Anil Prabhakar}
\email{anilpr@ee.iitm.ac.in}
\affiliation{Department of Electrical Engineering, Indian Institute of Technology Madras, Chennai, India}

\date{\today}

\begin{abstract}
Syndrome measurements in quantum error correction carry information on the noise of the hardware.
Existing syndrome-based estimators learn Pauli fault probabilities of one circuit, not parameters of the device.
We fit a non-Pauli noise model of the device to experimental syndrome shots.
The model has relaxation, dephasing, coherent over-rotation, crosstalk, readout and reset errors, leakage, and a high-noise state of single shots.
The proposed hierarchical fit adds parameters in four orders: hardware defects, noise of each qubit and coupler, pairwise correlations, and higher-order correlations.
On 13/13 experiments with superconducting qubits (IBM), trapped ions (Quantinuum), neutral atoms (Infleqtion) and silicon spins (RIKEN), the hierarchical fit achieves closer replication of device behaviour than the Pauli baseline, in some cases by up to a $10\times$ lower $z$ score.
Parameters fitted on one experiment predict another experiment on the same device and day with a lower detector score than the Pauli baseline in all 8 of the tested pairs, demonstrating out of distribution generalization.
\end{abstract}

\maketitle

\section{Introduction}
\label{sec:intro}

Quantum error correction protects quantum information from the noise of a quantum device.
A code stores one logical qubit in many physical qubits~\cite{dennis2002}.
The circuit of the code measures parities of groups of physical qubits, called syndromes, in repeated rounds. A decoder then uses the syndromes to find a correction.
A logical error is an error on the logical qubit that remains, or gets created, after the correction. The logical error rate is the fraction of the shots of the circuit that have a logical error.
If the error rates of the physical operations are below a threshold, the logical error rate falls when the code gets larger~\cite{dennis2002,google2025}.

An error changes some of these parities.
The syndromes therefore carry information about the noise itself.

Earlier work uses the syndromes to learn Pauli noise, in which qubits receive random Pauli errors~\cite{wagner2021,wagner2022,wagner2023}.
Zheng \emph{et al.}\ gave the conditions under which this works for errors from every operation of the circuit~\cite{zheng2026}.
Further work learns detector error models from syndrome data~\cite{takou2025,blumekohout2025,arms2025}.

These methods however learn the probabilities of Pauli faults only.
These probabilities describe one circuit, not physical parameters of the device such as a relaxation time or a gate error.
Zheng \emph{et al.}\ tested their method only on simulated shots.
We extend their work to test on published shots from real devices also.

We fit a physical noise model of the device to its syndrome data.
The unknowns are the parameters of the model, such as the qubit relaxation times and gate error rates.
The vendor of a device reports values from calibration, which we call the reported values.
They only set the initial value of each parameter.

We use a Clifford simulator with the ability to sample non-Pauli noise~\cite{qliff} to act as the modelled device.
We build on the relation between detector parities and fault probabilities of Ref.~\cite{zheng2026}.
For most parameters, this relation gives the prediction and its derivative in closed form.

We fit the model in four steps, called orders.
Each order adds one kind of noise:
\begin{itemize}
\item \emph{Order 0, hardware defects.} Dead qubits or faulty syndromes.
\item \emph{Order 1, per qubit and gate.} Gate errors, relaxation ($T_1$), dephasing ($T_\phi$), readout and reset errors, and preparation errors. These affect how often single detectors fire.
\item \emph{Order 2, joint detectors.} Crosstalk between neighbours, joint readout errors, and coherent over-rotations. These change how often pairs of detectors fire together.
\item \emph{Order 3, higher order correlations.} Leakage out of the qubit states, and a high-noise state that affects a whole shot. These change how many detectors fire in one shot.
\end{itemize}
We split the shots of an experiment into the even-numbered and the odd-numbered shots.
We fit on one half and score on the other, then swap the halves, so every shot is scored once. For each order, the fit is kept if its gain on the held-out shots exceeds two standard errors, and rejected otherwise.
After the orders are chosen, we fit the kept orders again on all the shots of the fit half. Our contributions are:
\begin{enumerate}
\item A hierarchical fit over orders of noise. Each order joins the model only if it improves the noise replication scores of the simulator on cross-validated tests (Sec.~\ref{sec:climb}).
\item More noise sources than Pauli faults: relaxation, dephasing, coherent over-rotation, crosstalk, readout and leakage (Sec.~\ref{sec:model}).
\item A check on real chips: published shots of real devices, compared with the estimator of Zheng \emph{et al.}~\cite{zheng2026}.
\end{enumerate}

\section{Notation and statements}
\label{sec:prelim}

\subsection{Shots and detectors}

The fit compares the model with the shots through the parities of sets of detectors.
A circuit of Clifford gates, resets and measurements is repeated $N$ times.
Each repetition is a shot.
A detector is a set of measurements whose parity has a fixed value when there is no noise~\cite{gidney2021}.
A detector fires (is set to 1) in a shot when its parity differs from that value.
A logical observable is a parity of measurements that gives the value of the logical qubit.
We treat a logical observable as one more detector, which a set can include.

Let $S_r$ be a set of detectors, with odd parity in $n$ of the $N$ shots.
The fit uses
\begin{equation}
y_r=-\ln\Bigl(1-\frac{2n}{N}\Bigr).
\label{eq:row}
\end{equation}
For example, odd parity in 5 of 100 shots gives $y_r=0.105$.

\subsection{Sites and faults}

The model describes noise by where it acts and by which detectors it flips.
A site $v$ is a place where noise can act: after a gate, during a wait, at a measurement or at a reset.
The channel of a site is a list of branches $c$, the faults of the site.
Fault $c$ has a weight $w_c$ and a map $\mathcal{E}_c$, and the channel acts on a state $\rho$ as
\begin{equation}
\mathcal{E}(\rho)=\Bigl(1-\sum_{c\in v}w_c\Bigr)\rho+\sum_{c\in v} w_c\,\mathcal{E}_c(\rho),
\label{eq:site}
\end{equation}
where each $\mathcal{E}_c$ is a reset or a Clifford gate.
The weights $w_c$ are functions of the parameters $\theta$ of the noise model~\cite{qliff}.

A fault $c$ occurs with probability $q_c(\theta)$ and flips a fixed set of detectors, its footprint.
Fault $c$ flips set $r$ if it flips an odd number of the detectors of the set.
A mechanism is the class of all faults with the same footprint.
A detector error model (DEM) is a list of the mechanisms with their probabilities.

\subsection{Parity relation}

The parity relation links the measured $y_r$ to the fault probabilities, and the fit rests on it.
Let $P_r$ be the probability that set $r$ has odd parity.
If the faults occur independently, each fault $c$ with probability $q_c$, then
\begin{equation}
-\ln(1-2P_r)=\sum_{c\ \mathrm{flips}\ r} x_c,
\quad x_c=-\ln(1-2q_c).
\label{eq:law}
\end{equation}
The fraction $n/N$ estimates $P_r$, so $y_r$ estimates the left side.
The right side is linear in the $x_c$.

As an example, take two detectors with three mechanisms: mechanism A flips detector 1, mechanism B flips detector 2, and mechanism AB flips both.
The sets $\{1\}$, $\{2\}$ and $\{1,2\}$ give
\begin{equation}
y_1=x_{\mathrm A}+x_{\mathrm{AB}},\quad y_2=x_{\mathrm B}+x_{\mathrm{AB}},\quad y_{12}=x_{\mathrm A}+x_{\mathrm B} .
\label{eq:pair}
\end{equation}
Mechanism AB is absent from $y_{12}$, because it flips two detectors of the set.
Then $x_{\mathrm{AB}}=(y_1+y_2-y_{12})/2$.

With $q_{\mathrm A}=1\%$, $q_{\mathrm B}=2\%$ and $q_{\mathrm{AB}}=0.5\%$, the first value is
\begin{equation*}
y_1=-\ln(1-2q_{\mathrm A})-\ln(1-2q_{\mathrm{AB}})=0.0303 .
\end{equation*}
In the same way, $y_2=0.0509$ and $y_{12}=0.0610$.
The fit adjusts the parameters that set $q_{\mathrm A}$, $q_{\mathrm B}$ and $q_{\mathrm{AB}}$ until the predicted values match the measured $y_r$.

The prediction $\hat y_r(\theta)$ of the model is a sum over sites,
\begin{align}
\hat y_r(\theta)&=-\sum_{v}\ln\bigl[1-2P_v(\theta)\bigr],\nonumber\\
P_v(\theta)&=\!\!\sum_{c\in v,\ c\ \mathrm{flips}\ r}\!\! q_c(\theta).
\label{eq:source}
\end{align}
Here $P_v$ is the probability that site $v$ flips set $r$.

A second example shows how a physical parameter enters.
The relaxation time $T_1$ is the mean time before a qubit falls from $|1\rangle$ to $|0\rangle$.
Let a qubit in a superposition wait $1~\mu$s, with $T_1=100~\mu$s.
The relaxation flips one detector with probability $(1-e^{-1/100})/2=0.50\%$ (Sec.~\ref{sec:physics}).
A readout error flips the same detector with probability $1.0\%$.
Then $y_r=0.0100+0.0202=0.0302$, and the detector fires with probability $1.49\%$.

\section{Noise model}
\label{sec:model}

The noise model sets the fault probabilities $q_c$ from physical parameters of the device.
Table~\ref{tab:model} lists every parameter.
A coupler is the element that couples a pair of qubits for a two-qubit gate.
On some hardware, such as ion traps, every pair of qubits may be a coupler.
The scope column states whether a parameter has one value for each qubit, one for each coupler, or one for the device.
The rows are grouped by the order in which the fit adds the parameter.

\begin{table*}
\caption{Parameters of the noise model. $\pone$, $\ptwo$ and $\pmeas$ are the device medians of the one-qubit gate error, the two-qubit gate error and the readout error, and $\bar t$ is the median duration of an operation. The fit does not search a parameter with an initial value of 0.}
\label{tab:model}
\begin{ruledtabular}
\begin{tabular}{lllll}
Scope & Noise process & Channel & Parameters & Initial value\\
\hline
\multicolumn{5}{l}{\emph{Order 1}}\\
Qubit & Decay at a measurement$^{*}$ & $|1\rangle\to|0\rangle$ & $\gamma_{\mathrm m}$ & 0\\
& Decay at a two-qubit gate$^{*}$ & Eq.~\eqref{eq:gad} & $\gamma_2$ & $1-e^{-\bar t_2/T_1}$\\
& Dephasing$^{*}$ & Eq.~\eqref{eq:t1} & $T_\phi$ & $\bar t/\pone$\\
& Frequency offset$^{*}$ & Eq.~\eqref{eq:detune} & $\delta$ & $\sqrt{\pone}/\bar t$\\
& Initial flip$^{*}$ & $X$ at the start of the shot & $p_X$ & $\pone$\\
& One-qubit gate error$^{*}$ & Eq.~\eqref{eq:depol} & $p_1$ & $10^{-3}$\\
& Readout error$^{*}$ & outcome flip, by state & $p_{\mathrm m}(1|0)$, $p_{\mathrm m}(0|1)$ & $10\,\pone$\\
& Relaxation$^{*}$ & Eq.~\eqref{eq:t1} & $T_1$ & $\bar t/\pone$\\
& Reset error$^{*}$ & by the state before it & $p_{\mathrm r}(1|0)$, $p_{\mathrm r}(1|1)$ & $\pone$\\
Coupler & Two-qubit gate error$^{*}$ & 15 Paulis, Eq.~\eqref{eq:depol} & $p_2$ & $10\,\pone$\\
\hline
\multicolumn{5}{l}{\emph{Order 2}}\\
Qubit & Stark shift$^{*}$ & $Z$ rotation of each neighbour & $\phi_{\mathrm m}$ & $2\arcsin\sqrt{\pone/10}$\\
Device & Coupler excitation & $ZZ$ on later gates & $p_{\mathrm e}$, $T_{\mathrm e}$, $p_{ZZ|\mathrm e}$ & $\ptwo/10$, $10\,\bar t_2$, 1\\
& Over-rotation & Eq.~\eqref{eq:turn1} & $\phi_{X,Y,Z}$, $\nu_{X,Y,Z}$ & $2\arcsin\sqrt{\pone/10}$ each\\
& Paired readout flip & two outcomes flip & $p_{\mathrm{mm}}$ & $\pmeas/10$\\
& Stray $ZZ$ of neighbours$^{*}$ & Eq.~\eqref{eq:zz} & $p_{ZZ}$ & $\ptwo/100$\\
\hline
\multicolumn{5}{l}{\emph{Order 3}}\\
Device & High-noise state & Fig.~\ref{fig:level} & $m$, $p_{\mathrm h}$ & $2$, $5\%$\\
& Leakage$^{*}$ & Sec.~\ref{sec:hidden} & $p_{\mathrm{leak}}$, $p_{\mathrm{ret}}$ & $\ptwo/10$, 1\\
\end{tabular}
\end{ruledtabular}
\par\smallskip{\raggedright\footnotesize $^{*}$The initial value is the vendor's reported value, where there is one, and else the value shown.\par}
\end{table*}

\subsection{Physical processes}
\label{sec:physics}

Each process of Table~\ref{tab:model} is a channel of the form of Eq.~\eqref{eq:site} at its sites.
We give each channel and its physical cause.

\emph{Gate errors.}
A one-qubit gate is followed by a depolarizing channel of strength $p_1$,
\begin{equation}
\mathcal{E}(\rho)=(1-p_1)\rho+\frac{p_1}{3}\bigl(X\rho X+Y\rho Y+Z\rho Z\bigr) .
\label{eq:depol}
\end{equation}
A two-qubit gate is followed by one of the 15 two-qubit Paulis other than the identity ($4\times4-1$), each with probability $p_2/15$.

The fit does not search $p_1$.
It stays at the reported value, because calibration measures this error well~\cite{seksaria2025}.
The one-qubit error acts only after the gates that the vendor reports it acts on.
A gate with no physical pulse, such as a virtual $Z$, is only a change of the reference frame.

\emph{Relaxation and dephasing.}
Let a qubit with relaxation time $T_1$ and pure dephasing time $T_\phi$ undergo a gate of duration $t$.
The two times combine in the coherence time $T_2$, with $1/T_2=1/(2T_1)+1/T_\phi$~\cite{krantz2019}.
The channel is then
\begin{align}
\mathcal{E}(\rho)={}&\tfrac12\bigl(e^{-t/T_1}+e^{-t/T_2}\bigr)\,\rho\nonumber\\
&+\bigl(1-e^{-t/T_1}\bigr)\,|0\rangle\!\langle0|\,\mathrm{Tr}\rho\nonumber\\
&+\tfrac12\bigl(e^{-t/T_1}-e^{-t/T_2}\bigr)\,Z\rho Z .
\label{eq:t1}
\end{align}
It takes the population $\rho_{11}$ of $|1\rangle$ to $e^{-t/T_1}\rho_{11}$ and the coherence $\rho_{01}$ to $e^{-t/T_2}\rho_{01}$.

The three coefficients are not negative when $T_2\le T_1$.
A stabilizer simulator then samples the channel as a mixture of a reset and a $Z$~\cite{garner2025}.
Where the coefficient of $Z\rho Z$ is negative, the fit sets it to 0.

The reset branch is not a Pauli.
Its probability to flip a detector depends on the state that the qubit has without noise.
The probability is 0 for a qubit in $|0\rangle$ and $1-e^{-t/T_1}$ for a qubit in $|1\rangle$.
For a qubit whose $Z$ value is not fixed, it is $(1-e^{-t/T_1})/4$ for each of $X$, $Y$ and $Z$~\cite{qliff}.

\emph{Decay at a two-qubit gate.}
A two-qubit gate can take a qubit from $|1\rangle$ to $|0\rangle$ more often than $T_1$ gives over the duration of the gate~\cite{sete2024,klimov2024}.
After each two-qubit gate, each of its qubits has the channel
\begin{equation}
\mathcal{E}(\rho)=(1-\gamma_2)\,\rho+\gamma_2\,|0\rangle\!\langle0|\,\mathrm{Tr}\rho,
\label{eq:gad}
\end{equation}
with one decay probability $\gamma_2$ for each qubit.\footnote{For one gate duration $t$, this is a relaxation time $T_{\mathrm{gate}}$ during the gate, written as $\gamma_2=1-\exp[-t\,(1/T_{\mathrm{gate}}-1/T_1)]$.}
The initial value of $\gamma_2$ is the reported value, else $1-e^{-\bar t_2/T_1}$ with the median duration $\bar t_2$ of a two-qubit gate.

\emph{Frequency offset.}
Dephasing has two parts.
$T_\phi$ describes the part that changes during the shot.
The second part is a constant frequency offset $\delta$ of the qubit, an error of its calibration.
Each qubit has one value of $\delta$.
A wait of duration $t$ rotates the qubit by the angle $\delta t$ about $Z$.

The interval ends with a $Z$ error of probability
\begin{equation}
q=\sin^2(\delta\,t_{\mathrm{tot}}/2).
\label{eq:detune}
\end{equation}
The sign of $\delta$ does not change $q$.
For example, $\delta=10^4$~rad/s and $t_{\mathrm{tot}}=10~\mu$s give $q=\sin^2(0.05)=0.25\%$, and $t_{\mathrm{tot}}=20~\mu$s gives $1.0\%$.

\begin{figure}[tbp]
\centering
\resizebox{\columnwidth}{!}{%
\begin{tikzpicture}[st/.style={inner sep=2pt}, arr/.style={->,>=stealth}, lab/.style={font=\footnotesize,fill=white,inner sep=1pt}]
\foreach \x/\t/\c/\p/\a/\b in {0/Measurement/m/(a)/{0}/{1}, 4.5/Reset/r/(b)/{|0\rangle}/{|1\rangle}} {
  \begin{scope}[xshift=\x cm]
    \node[font=\footnotesize] at (1.3,2.05) {\p\ \t};
    \node[st] (s0) at (0,1.4) {$|0\rangle$};
    \node[st] (s1) at (0,0) {$|1\rangle$};
    \node[st] (o0) at (2.6,1.4) {$\a$};
    \node[st] (o1) at (2.6,0) {$\b$};
  \end{scope}
  \ifdim\x pt=0pt
    \draw[arr] (s0) -- node[lab,above] {$1-p_{\mathrm m}(1|0)$} (o0);
    \draw[arr] (s1) -- node[lab,below] {$1-p_{\mathrm m}(0|1)$} (o1);
    \draw[arr] (s0) -- node[lab,pos=0.27] {$p_{\mathrm m}(1|0)$} (o1);
    \draw[arr] (s1) -- node[lab,pos=0.27] {$p_{\mathrm m}(0|1)$} (o0);
  \else
    \draw[arr] (s0) -- node[lab,above] {$1-p_{\mathrm r}(1|0)$} (o0);
    \draw[arr] (s1) -- node[lab,below] {$p_{\mathrm r}(1|1)$} (o1);
    \draw[arr] (s0) -- node[lab,pos=0.27] {$p_{\mathrm r}(1|0)$} (o1);
    \draw[arr] (s1) -- node[lab,pos=0.27] {$1-p_{\mathrm r}(1|1)$} (o0);
  \fi
}
\end{tikzpicture}%
}
\caption{Each arrow is labelled with its probability. (a)~From the state of the qubit to the outcome of the measurement. (b)~From the state before a reset to the state after it.}
\label{fig:readout}
\end{figure}
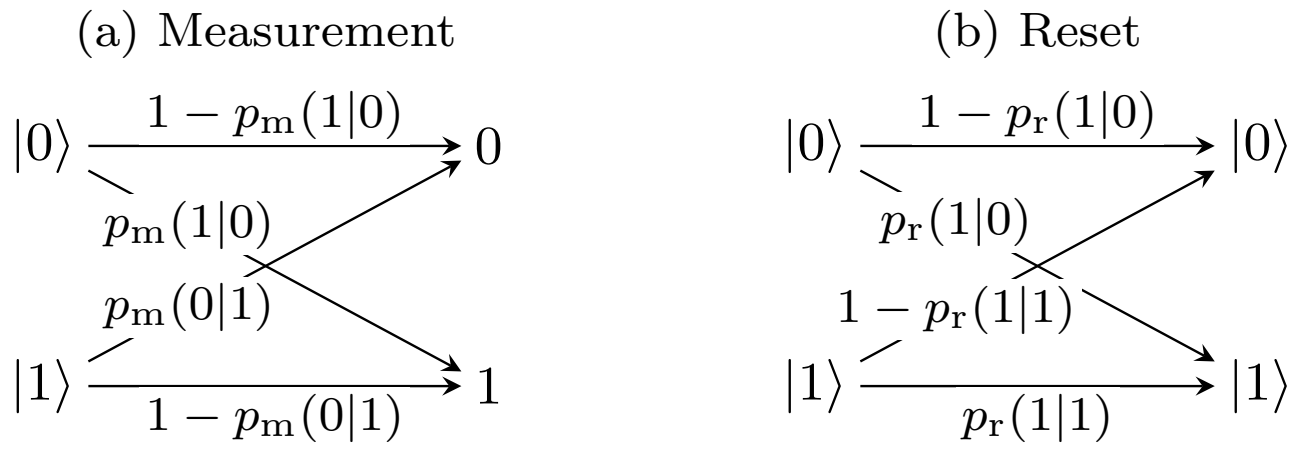

\emph{Measurement and reset.}
Figure~\ref{fig:readout} shows the error probabilities of both.
Many resets measure the qubit and then flip it if it reads 1.
A qubit in $|0\rangle$ that is read as 1 is thus flipped into $|1\rangle$.
A measurement also takes a qubit from $|1\rangle$ to $|0\rangle$ with probability $\gamma_{\mathrm m}$, because a measurement can change the state of its qubit~\cite{sank2016}.

\emph{Over-rotation.}
Over-rotation is a coherent error, a unitary over- or under-rotation of the intended gate.
Each gate is followed by a rotation with a mean part and a random part.
For small angles, the rotation is
\begin{equation}
\exp\Bigl[-\frac{i}{2}\sum_{P\in\{X,Y,Z\}}(\phi_P+\eta_P)\,P\Bigr],
\label{eq:turn1}
\end{equation}
with mean angles $\phi_P$ and random angles $\eta_P \in \mathcal{N}(0, \nu_P)$ for each axis.
Averaged over $\eta_P$, the random part about $P$ is the Pauli $P$ with probability $(1-e^{-\nu_P^2/2})/2$.

\emph{Stark shift.}
The photons of a measurement shift the frequency of a coupled qubit~\cite{blais2021}.
A measurement rotates each neighbour that waits during it by an angle $\phi_{\mathrm m}$ about $Z$.
Like the errors above, these rotations are coherent.
The model applies them to every qubit.

\emph{Stray $ZZ$.}
A coupling that is not fully off leaves a $ZZ$ interaction between neighbours~\cite{mundada2019}.\footnote{Visualized as an extra ``ZZzzz'' on the error.}
Two neighbours on the coupling map get a $ZZ$ error with probability $p_{ZZ}$ in each gate step of duration $t_{\mathrm{step}}$.
Over a wait $t$, the probability is
\begin{equation}
\tfrac12\bigl[1-(1-2p_{ZZ})^{t/t_{\mathrm{step}}}\bigr].
\label{eq:zz}
\end{equation}
The model omits this process when every pair of qubits is coupled, as for ions and atoms.

\emph{Paired readout flip.}
Take two qubits within two couplers of each other, measured in the same layer.
Their outcomes flip together with probability $p_{\mathrm{mm}}$, and the qubits do not change.
This form represents readout crosstalk, which multiplexed readout has at a low level~\cite{heinsoo2018}.
Two-bit readout flips have been measured on IBM and Rigetti devices~\cite{bravyi2021,maciejewski2021}.

\emph{Coupler excitation.}
A gate excites its coupler with probability $p_{\mathrm e}$, and an excited coupler degrades the next gates on the pair~\cite{yang2024,simakov2023,marxer2026}.
The excitation decays with a time $T_{\mathrm e}$.
During the excitation, each later gate on the pair gets a $ZZ$ error with probability $p_{ZZ|\mathrm e}$.
This $ZZ$ error stands in for the unknown action of an excited coupler.

\subsection{Hidden-state processes}
\label{sec:hidden}

Two processes keep a hidden state that lasts over many operations: leakage, and a high-noise state of the whole shot.

\emph{Leakage.}
Leakage takes a qubit out of the states $|0\rangle$ and $|1\rangle$.
A two-qubit gate on a pair in $|11\rangle$ leaks its target qubit with probability $p_{\mathrm{leak}}$.
A leaked qubit skips its gates and gives a random outcome.
A reset returns it with probability $p_{\mathrm{ret}}$.
Leakage makes errors that are correlated over rounds~\cite{mcewen2021,miao2023}.

\begin{figure}[tbp]
\centering
\begin{tikzpicture}[st/.style={circle,draw,minimum size=13mm,font=\footnotesize,align=center},arr/.style={->,>=stealth},lab/.style={font=\footnotesize}]
  \node[st] (a) at (0,0) {normal\\$\times1$};
  \node[st,fill=black!10,line width=0.9pt] (b) at (3,0) {high\\$\times m$};
  \draw[arr] (a) to[bend left=25] node[above,lab] {$p_{\mathrm h}$} (b);
  \draw[arr] (b) to[bend left=25] node[below,lab] {$1-p_{\mathrm h}$} (a);
  \draw[arr] (a) to[out=150,in=210,looseness=5] node[left,lab] {$1-p_{\mathrm h}$} (a);
  \draw[arr] (b) to[out=30,in=-30,looseness=5] node[right,lab] {$p_{\mathrm h}$} (b);
\end{tikzpicture}
\caption{The two states of a shot. In the high-noise state, every probability of the other processes is multiplied by $m$. A shot is in the high-noise state with probability $p_{\mathrm h}$.}
\label{fig:level}
\end{figure}
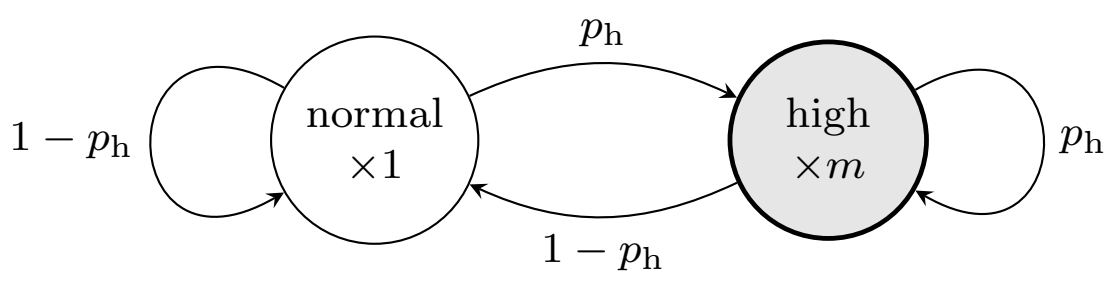

\emph{High-noise state.}
Each shot starts in one of two states, independent of the shot before (Fig.~\ref{fig:level}).
A relaxation time that changes in time is one known cause of such a state~\cite{klimov2018}.
Radiation can also raise the errors of all qubits at once, in short bursts~\cite{mcewen2022}.

\subsection{Excluded processes}
We use one model for every device.
It thus excludes noise processes that are specific to one kind of hardware, such as atom loss for ions and atoms, or similar processes for superconducting hardware.

\section{Estimator}
\label{sec:fit}

\subsection{Data and likelihood}

The fit finds the parameters $\theta$ whose predictions best match the shots.
It compares model and shots in equations numbered by $r$: one for each detector set, and one for each bin of the statistics of Sec.~\ref{sec:sim}.
Equation $r$ compares the measured $y_r$ with the prediction $\hat y_r(\theta)$.
The detector sets are of three kinds, and come from the footprint $F$ of each mechanism of the initial model.

The quantity $1-2n/N$ of Eq.~\eqref{eq:row} is a mean over $N$ shots, with variance $(1-(1-2P_r)^2)/N$.
As $n$ is binomial, $y_r$ is close to normal for large $N$, with mean $f_r\,\hat y_r(\theta)$ and standard deviation $\sigma_r$.
Here $f_r$ is the correction factor of Eq.~\eqref{eq:factor}, for effects such as leakage that $\hat y_r$ misses.
By the delta method, the standard deviation is
\begin{align}
\sigma_r=\sqrt{\frac{e^{2f_r\hat y_r(\theta)}-1}{N}}\ &\text{s.t.} \ 1-e^{-2f_r\hat y_r}\ge \frac2N, \\
1-2P_r&=e^{-f_r\hat y_r(\theta)} .
\label{eq:weight}
\end{align}

The residual of equation $r$ is $z_r(\theta)=[\,f_r\,\hat y_r(\theta)-y_r\,]/\sigma_r$.
With each equation treated as independent, the log-likelihood is
\begin{equation}
\ell(\theta)=-\frac12\sum_r z_r(\theta)^2 .
\label{eq:ll}
\end{equation}
The sets share shots, so the log-likelihood is a composite likelihood~\cite{varin2011}.
It overcounts the information in the shots, and the fit corrects for this in two ways.

First, from the second iteration of the search, the fit weighs the sets by their joint covariance.
For two sets $r$ and $r'$ on the same shots, the covariance is
\begin{equation}
\Cov(y_r,y_{r'})=\frac1N\Bigl[\exp\Bigl(2\!\!\sum_{c\ \text{flips both}}\!\!x_c\Bigr)-1\Bigr].
\label{eq:cov}
\end{equation}
The fit multiplies the residuals by the inverse Cholesky factor of this matrix to `whiten' the distribution.

\subsection{Prediction and derivative}

At each $\theta$, the search needs the prediction of every equation and its derivative in each parameter, which tells it which way to move.
Let $a_j=\ln(\theta_j/\theta_j^0)$ for parameter $j$ with initial value $\theta_j^0$.
The derivative of the parity relation is
\begin{equation}
\frac{\partial\hat y_r}{\partial a_j}
=\sum_v\frac{2}{1-2P_v}\sum_{c\in v,\ c\ \mathrm{flips}\ r}\frac{\partial q_c}{\partial a_j}.
\label{eq:slope}
\end{equation}

Only the fault probabilities $q_c(\theta)$ depend on $\theta$; the footprints do not.
The derivative $\partial q_c/\partial a_j$ has no closed form, so we take a finite difference of $10^{-6}$ in $a_j$.
Parameters that share no fault form one group, and the derivative needs one calculation of all $q_c$ for each group, not for each parameter.

\subsection{Simulated corrections}
\label{sec:sim}

The prediction $\hat y_r$ misses effects that depend on the state of a qubit: resets, state-dependent readout error, leakage and the high-noise state.
At most it contains their averages.
We correct it with a simulation of the full model.
The search works in iterations, each starting at some $\theta'$.
At $\theta'$, let $y_r^{\mathrm{sim}}(\theta')$ be the value of $y_r$ on the simulated shots.
The correction factor of equation $r$ is
\begin{equation}
f_r=\frac{y_r^{\mathrm{sim}}(\theta')}{\hat y_r(\theta')} \quad -2 \le \log(f_r) \le 2,
\label{eq:factor}
\end{equation}
and the prediction of equation $r$ is $f_r\,\hat y_r(\theta)$.
The fit keeps $f_r$ fixed through the iteration. An iteration uses $4N$ simulated shots.

A hidden-state parameter changes the parity of few detector sets.
Four other statistics respond to it, and each of their bins gives one more equation:
\begin{enumerate}
\item The histogram of the number of fired detectors in a shot, in bins of at least 100 shots.
\item The correlation of the fired detectors of two measurement layers, for layers up to 8 apart.
\item The covariance of the detector pairs that none of our current mechanisms connect
\item The logical error rate of minimum-weight perfect matching (MWPM)~\cite{dennis2002,higgott2025}, for a circuit with a logical observable. Its decoder prior is the DEM of the initial model.
\end{enumerate}

A bin $r$ has the value $y_r$ on the shots and $y_r^{\mathrm{sim}}$ on the simulated shots.
The derivative of $y_r^{\mathrm{sim}}$ in a hidden-state parameter is a central finite difference of $\pm0.25$ in $a_j$, from two simulations.
Both simulations use the same random numbers, which can lower the variance of a difference~\cite{glasserman1992}.

\emph{Decoder statistic.}
We also match the logical error rate of a decoder, the quantity that matters most in practice.
Two models can agree on every detector set and still give different logical error rates, because a logical error depends on all the fired detectors together, not on small groups of them. Therefore
for each basis with a logical observable, the fit also matches the logical error rate of correlated matching (XPM)~\cite{fowler2013} whose decoder prior is the DEM.
The statistic compares the logical error rate $y_r$ on the real shots with the rate $y_r^{\mathrm{sim}}$.

Let $u=1$ for a simulated shot that fails, and $e_i=1$ if mechanism $i$ occurred in that shot.
The derivative in the probability $q_i$ of the mechanism is the likelihood-ratio estimate
\begin{equation}
\frac{\partial y_r^{\mathrm{sim}}}{\partial q_i}=\frac{\Cov(u,e_i)}{q_i(1-q_i)}.
\label{eq:lr}
\end{equation}

\subsection{Prior and search}

The fit minimizes the squared residuals of all equations plus a prior on the parameters.
The estimate is
\begin{equation}
\hat a=\arg\min_a\ \frac12\sum_r z_r(a)^2+\frac12\,a^{\mathsf T}\Lambda a,
\label{eq:map}
\end{equation}
where $a$ is the vector of the $a_j$ and the sum is over all equations.
The prior matrix $\Lambda$ is diagonal, with entries as the inverse prior variances $\sigma_j^{-2}$ scaled by the design effect (Appendix~\ref{sec:bars}).
A bin $r$ of a statistic has $z_r=(y_r^{\mathrm{sim}}-y_r)/\sigma_r$.
The estimate of parameter $j$ is $\hat\theta_j=\theta_j^0e^{\hat a_j}$.

The last term of Eq.~\eqref{eq:map} is the prior.
Its centre is the initial value $\theta_j^0$ of Table~\ref{tab:model}. Each iteration minimizes Eq.~\eqref{eq:map} by damped Gauss--Newton~\cite{madsen2004}. After an iteration, the fit simulates again at the new parameters, with the same random numbers. 

\section{Hierarchical fit}
\label{sec:climb}

A joint fit searches all parameters of the model at once, and it gives a value for every noise process.
The hierarchical fit adds the parameters in groups, the orders 0 to 3, and accepts each order only if it passes the rule of Sec.~\ref{sec:decide}. The hierarchical fit can thus stop at a lower order when the shots do not support a higher one.

\subsection{Specific considerations on Orders}

The parameters are grouped by the smallest kind of data that responds to them.
Order 1 holds the parameters of single qubits and couplers, which change how often single detectors fire.
Order 2 holds noise that correlates two detectors, and order 3 noise that correlates many detectors or whole shots.
Order 0 holds hardware defects, which change the circuit rather than the noise.

Each order has a signal in the shots, which shows whether the order is needed, and a decision rule that decides it.

\emph{Order 0: defects.}
A defect changes the circuit, not the noise.
To segregate a large readout error from a defect, we test for it. Each test has a false-alarm rate $\alpha\approx0.27\%$, the tail beyond $3\sigma$, shared among its $D$ candidates.
\begin{itemize}
\item \emph{Inverted detectors.} Independent faults cannot make a detector fire in more than half of the shots, so a detector that fired $n$ of $N$ shots is flagged if $\Pr[\mathrm{Bin}(N,\tfrac12)\ge n]<\alpha/D$.
\item \emph{Dead qubits.} A qubit is dead when its parities are random.
\end{itemize}

\emph{Order 1: single qubits and couplers.}
The search starts at the vendor reported value.

A reset that fails far more often than the other resets has to be found out by its corresponding syndromes.
A reset is tested on the next outcome of its qubit after an outcome of 0.
Let $n'$ of $N'$ such outcomes differ, and $\tilde p$ be the median of $n'/N'$ over the qubits.
The reset is flagged if $\Pr[\mathrm{Bin}(N', \min(\tfrac12,10\tilde p))\ge n']<\alpha/D$ for the $D$ tested resets.
A flagged reset starts at $p_{\mathrm r}(1|0)=(n'/N'-\tilde p)/(1-2\tilde p)$.

\subsection{Decision rule}
\label{sec:decide}

We split the fit half into two parts, the even and the odd shots, counted within the fit half.
We fit the present model and the candidate on one part and evaluate both on the other part, and then swap the parts.
Equation $r$ has the log-likelihood $\ell_r=-z_r^2/2$, and the log-likelihood of a model is the sum over equations.
A candidate is accepted if its held-out log-likelihood is more than two standard errors higher than that of the present model.

Order $k\in\{2,3\}$ is tried only if $\chi^2_k=\sum z_r^2>\mu_\chi+2\sigma_\chi$ on the held-out part, the sum running over the equations of order $k$, with $\mu_\chi$ and $\sigma_\chi$ the mean and standard deviation of $\chi^2_k$ over 4 simulations.

\subsection{Examples}
\label{sec:toy}
\emph{Controlled test.}
Before applying the hierarchical fit to a real device, we test that it recovers the parameters of artificial noise on a simulated device.
The device is a chain of 6 qubits, with a five qubit repetition code and an idle sixth qubit.
Each basis has $N=20\,000$ shots, measured for 4 rounds, in the $X$ and $Z$ basis.
Our artificial vendor reported values are $p_1=0.2\%$, $p_2=1\%$ and a readout error of $1\%$.

The true model has noise of orders 1 to 3.
In the controlled test, the fit accepts all three orders and recovers the true model (Table~\ref{tab:toy}). While the controlled test passes, in practice there may also be false positives for noise processes that the model lacks.

\begin{table}
\caption{True and recovered values of the controlled test. The readout errors are those of qubits 0 to 4, in this order.}
\label{tab:toy}
\begin{ruledtabular}
\begin{tabular}{clll}
Order & Noise & True & Recovered\\
\hline
1 & 4 two-qubit gate errors & 1.5\% each & 1.1, 1.4, 0.9, 0.9\%\\
1 & readout error, 0$\to$1 & 1, 2, 1, 3, 1\% & 0.7, 2.1, 1.1, 2.5, 0.6\%\\
1 & readout error, 1$\to$0 & 1, 2, 1, 3, 1\% & 0.3, 0.3, 0.2, 2.3, 0.9\%\\
2 & paired readout flip & 2\% & 2.0\%\\
3 & high-noise multiplier & 3 & 2.9\\
3 & high-noise probability & 10\% & 11.2\%\\
\end{tabular}
\end{ruledtabular}
\end{table}

\emph{Device example.}
Table~\ref{tab:fez} gives the scores of each model of the hierarchical fit on the held-out half of the IBM Fez $Z$ experiment.
The fit accepts orders 1 and 2 and not order 3, and the accepted model is closer to the device than the vendor reported values, the joint fit and the Pauli baseline. In addition, we can also see that the hierarchical fit has better accuracy than the joint fit, despite having the same data.

\begin{table}
\caption{Scores on the held-out half of IBM Fez $Z$. Detector score: root mean square $z$ of the detector statistics. Decoder score: root mean square of $z$ over the decoder failures.}
\label{tab:fez}
\begin{ruledtabular}
\begin{tabular}{lrr}
Model & Detector score & Decoder score\\
\hline
Vendor reported values & 4.24 & 2.87\\
Joint fit & 1.77 & 1.39\\
Hierarchical orders 1, 2 & 1.73 & 0.98\\
Hierarchical order 1 & 1.77 & 1.31\\
Hierarchical all orders (forced) & 1.54 & 1.31\\
Pauli baseline & 2.48 & 2.50\\
\end{tabular}
\end{ruledtabular}
\end{table}

\section{Results}
\label{sec:results}

\subsection{Data and score}
\label{sec:data}

\begin{table*}
\caption{The 13 experiments cover superconducting qubits (IBM), trapped ions (Quantinuum), neutral atoms (Infleqtion) and silicon spins (RIKEN). $d$ is the code distance, and $[[10,2,3]]$ is a code with 10 physical qubits, 2 logical qubits and distance 3. Shots are the shots of both halves. Circuits `provided' are the circuits which were included in the datasets and `reconstructed' are ones we have reconstructed from their text description.}
\label{tab:data}
\begin{ruledtabular}
\begin{tabular}{lllllr}
Label & Device & Experiment & Data & Circuit & Shots\\
\hline
Hel & Quantinuum Helios & state preparation and measurement, 16 qubits & \cite{ransford2025} & provided & 400\\
H2-2 & Quantinuum H2-2 & $[[10,2,3]]$ code, memory, 5 rounds & \cite{luthra2026} & provided & 500\\
H2-1 & Quantinuum H2-1 & mirror circuit, 32 qubits, length 10 & \cite{moses2023} & provided & 100\\
pitX, pitZ & IBM Pittsburgh & repetition code, $d=11$, 3 rounds, $X$ and $Z$ & \cite{stein2026} & provided & 2048 each\\
kinX, kinZ & IBM Kingston & repetition code, $d=5$, 3 rounds, $X$ and $Z$ & \cite{stein2026} & provided & 8192 each\\
fezX, fezZ & IBM Fez & repetition code, $d=9$, 3 rounds, $X$ and $Z$ & \cite{stein2026} & provided & 2048 each\\
miaX, miaZ & IBM Miami & surface code, $d=5$, 5 rounds, $X$ and $Z$ & \cite{drouet2026} & provided & 4096 each\\
Inf & Infleqtion & Gottesman benchmark circuit, 2 atoms & \cite{bedalov2024} & reconstructed & 1031\\
RIK & RIKEN silicon & three-qubit phase-flip code, no injected error & \cite{takeda2022} & reconstructed & 2000\\
\end{tabular}
\end{ruledtabular}
\end{table*}

Table~\ref{tab:data} lists the experiments.

The score compares statistics of the simulated shots and the real shots.
The detector statistics are:
\begin{itemize}
\item The rate of each detector.
\item The rate at which two detectors that share a mechanism of a decoder prior fire together.
\item The fraction of shots in which more detectors fire than the 50th, 90th and 99th percentile of the number fired, taken over the real and simulated shots together.
\end{itemize}
The decoder failures are the logical error rates of two decoders: XPM~\cite{fowler2013}, and belief propagation (BP) with ordered-statistics decoding (OSD)~\cite{panteleev2021,roffe2020}.
Each decoder uses two decoder priors: the DEM of the reported values and that of the fitted model. Each statistic gives a deviation
\begin{equation}
z=\frac{\text{model}-\text{device}}{\sigma},
\label{eq:z}
\end{equation}
where $\sigma$ is the standard deviation of the difference.
A negative $z$ means that the fitted model fires or fails less often than the device. We will report the RMS score for both decoder scores, and detector statistics.
Table~\ref{tab:results} gives the detector and decoder scores of the hierarchical fit, the joint fit and the baseline. We can see clearly that both the joint and hierarchical fit outperform the previous state of the art, and in most cases, the hierarchical fit beats the joint fit, By virtue of having to search less parameters on an average. In order to, however, verify that we have recovered the device parameters correctly, we will do an additional cross-circuit check.

\begin{table*}
\caption{The hierarchical fit searches fewer parameters than the joint fit and has similar detector and decoder scores. Parameters: searched in the last fit on the even half. Detector: root mean square $z$. Decoder: root mean square $z$. Baseline: the Pauli baseline, median of 3 resamples. Each cell of the hierarchical and joint fits is from one fit and has no error bar. Bold: the lowest value of a row in each group. --: no decoder score, because the circuit has no logical observable or no shot fails on either side.}
\label{tab:results}
\begin{ruledtabular}
\begin{tabular}{lrrrrrrrr}
 & \multicolumn{1}{c}{Parameters} & \multicolumn{3}{c}{Detector rms $z$} & \multicolumn{3}{c}{Decoder rms $z$}\\
Device & Hierarchical & Joint & Hierarchical & Joint & Baseline & Hierarchical & Joint & Baseline\\
\hline
Quantinuum Helios & 28 & 75 & \textbf{1.00} & 1.05 & 2.64 & --& --& -- \\
Quantinuum H2-2 & 100 & 262 & \textbf{0.72} & 0.78 & 1.25 & 1.43 & \textbf{1.17} & 4.51 \\
Quantinuum H2-1 & 128 & 416 & 0.93 & \textbf{0.84} & 1.07 & --& --& -- \\
IBM Pittsburgh $X$ & 920 & 1002 & 4.52 & \textbf{2.07} & 5.60 & 1.45 & \textbf{0.98} & 2.23 \\
IBM Pittsburgh $Z$ & 804 & 834 & 1.79 & \textbf{1.67} & 6.31 & --& --& -- \\
IBM Kingston $X$ & 771 & 928 & \textbf{1.74} & 1.85 & 10.21 & \textbf{3.52} & 3.58 & 37.84 \\
IBM Kingston $Z$ & 726 & 837 & 1.92 & \textbf{1.82} & 14.45 & \textbf{5.31} & 5.42 & 100 \\
IBM Fez $X$ & 941 & 1063 & \textbf{1.66} & 1.83 & 2.96 & 2.31 & \textbf{2.02} & 2.27 \\
IBM Fez $Z$ & 823 & 951 & \textbf{1.77} & \textbf{1.77} & 2.48 & 1.52 & \textbf{1.39} & 2.50 \\
IBM Miami $X$ & 542 & 544 & \textbf{1.43} & 1.44 & 2.37 & 2.71 & \textbf{2.38} & 11.62 \\
IBM Miami $Z$ & 481 & 519 & 1.49 & \textbf{1.41} & 2.41 & 2.41 & \textbf{2.28} & 21.33 \\
Infleqtion & 14 & 24 & \textbf{1.22} & 1.43 & 1.82 & --& --& -- \\
RIKEN silicon & 13 & 45 & \textbf{1.48} & 2.04 & 2.25 & --& --& -- \\
\end{tabular}
\end{ruledtabular}
\end{table*}

\section{Cross-circuit check}
\label{sec:xcirc}

A fit gives physical parameters of the device, so the same parameters must also describe other circuits on the device.
We fit one experiment and simulate a different experiment on the same device and day with the fitted parameters.
We score this prediction on the shots of the second experiment, in the same way as a held-out fit.
The baseline stores the probabilities of the mechanisms of the first circuit, so for the second circuit each fault site takes the scale learned for the same gate and qubits, and a site that the first circuit lacks keeps its start value.
Table~\ref{tab:xcirc} gives the scores.

\begin{table*}[tbp]
\caption{Prediction of the second experiment by the parameters fitted on the first. Detector score: root mean square $z$ of the detector statistics. Decoder score: root mean square of $z$ over the decoder failures. Own: the second experiment fitted on its own shots. Cross: the parameters fitted on the first experiment. Bold: Cross lower than Baseline. Baseline: the Pauli baseline fitted on the first experiment and applied to the second. $X_+$, $X_-$, $Z_0$ and $Z_1$: the logical state $|+\rangle$, $|-\rangle$, $|0\rangle$ or $|1\rangle$, prepared and measured in that basis.}
\label{tab:xcirc}
\begin{ruledtabular}
\begin{tabular}{lrrrrrr}
 & \multicolumn{3}{c}{Detector score} & \multicolumn{3}{c}{Decoder score}\\
Fit $\to$ prediction & Own & Cross & Baseline & Own & Cross & Baseline\\
\hline
IBM Kingston $X_-\to Z_1$ & 1.9 & \textbf{11.3} & 17.4 & 5.3 & \textbf{17} & 136\\
IBM Kingston $Z_1\to Z_0$ & 3.3 & \textbf{5.9} & 17.3 & 9.2 & \textbf{2.7} & 66\\
IBM Kingston $d=5\to d=7$ & 2.6 & \textbf{5.4} & 7.6 & 2.4 & \textbf{2.5} & 6.3\\
IBM Fez $X_+\to Z_1$ & 1.8 & \textbf{4.8} & 4.8 & 1.5 & 3.2 & 2.0\\
IBM Fez $Z_1\to Z_0$ & 1.3 & \textbf{4.0} & 4.0 & 1.3 & 0 & 0.39\\
IBM Pittsburgh $Z_0\to X_+$ & 4.5 & \textbf{9.5} & 11.6 & 1.5 & \textbf{2.1} & 3.0\\
IBM Pittsburgh $X_+\to X_-$ & 2.7 & \textbf{5.0} & 6.3 & 1.7 & \textbf{1.6} & 4.6\\
IBM Miami $X_+\to Z_0$ & 1.5 & \textbf{1.7} & 4.3 & 2.4 & \textbf{3.2} & 18\\
\end{tabular}
\end{ruledtabular}
\end{table*}

The two experiments of each pair share about 70\% of their qubits, and parameters of the other qubits stay at their reported values.

\section{Conclusion}

The hierarchical fit extracts the parameters of a non-Pauli noise model of a device from syndrome shots, and adds a group of parameters only if held-out shots support it.
On 13 experiments with four kinds of qubits, its detector score is lower than that of the Pauli baseline in all 13, and its decoder score in 7 of the 8 experiments with decoder failures.
It searches up to a third fewer parameters than a joint fit, with similar or better scores.
Parameters fitted on one experiment predict another experiment on the same device and day with a lower detector score than the Pauli baseline in 8 of 8 pairs, and a lower decoder score in 6 of 7 (Table~\ref{tab:xcirc}).

Future work for this direction includes better tuning of the threshold, the block sizes and the random numbers of the simulation. Currently, the seed alone can change the results by up to 2 standard deviations. The circuits used here are all Clifford circuits, a denser space would give us more signal to fit the results better. There are also higher order moments that are currently not used in the fit and will result in a more well tuned model.

\section*{Author contributions}
All authors contributed equally to this work. Large language models and Grammarly were used for grammar checking and language editing, bibliographic search, checking code and calculations. The authors checked all results and are fully responsible for the work.

\begin{acknowledgments}
We would like to thank the Mphasis F1 Foundation for their financial support.
\end{acknowledgments}

\appendix

\section{Error bars}
\label{sec:bars}

The error bars come from blocks of consecutive shots.
The design effect of a parameter is the ratio of two variances: the variance from the blocks below over the variance that treats the shots as independent, Eq.~\eqref{eq:ll}.
Unlike shots treated as independent, the blocks include the drift of the device during the experiment.
The shots are divided in at most 64 blocks of consecutive shots, whose length is a multiple of 64 shots.
With 64 blocks, the variance from the blocks has 63 degrees of freedom, and Student's $t$ distribution with 63 degrees of freedom is within 1\% of the normal distribution.
Let $z$ be the vector of the $z_r$, $G_{rj}=(f_r/\sigma_r)\,\partial\hat y_r/\partial a_j$ its derivative in $a_j$, and $A=G^{\mathsf T}G+\Lambda$. The covariance of $\hat a$ is the sandwich form of a model that is not exact~\cite{white1982},
\begin{equation}
\Cov(\hat a)=A^{-1}MA^{-1},\quad M=G^{\mathsf T}\Bigl[\sum_{b}z^{(b)}z^{(b)\mathsf T}\Bigr]G,
\label{eq:sandwich}
\end{equation}
where $z^{(b)}$ is the part of $z$ from block $b$.
For a detector set, $z^{(b)}_r$ is the deviation that block $b$ adds to the mean $1-2n/N$ beyond its share, divided by that mean and by $\sigma_r$, as the delta method gives; for a bin of a statistic, it is the deviation that block $b$ adds to the bin, divided by $\sigma_r$.
The parts are whitened as $z$ is, and $G^{\mathsf T}z^{(b)}$ is thus the part of the gradient from that block.
With 64 shots or fewer, there is one block, and the part of $M$ from the shots is $G^{\mathsf T}G$, as for independent equations.
The prior adds the term $\Lambda\,\mathrm{diag}(\sigma_j^2)\,\Lambda$ to $M$, as pseudo-shots of the prior, so that with no shots $\Cov(\hat a)$ is the prior covariance $\mathrm{diag}(\sigma_j^2)$.
The error bar of $\theta_j$ is a factor, $\exp[\sdev(\hat a_j)]$ with the standard deviation $\sdev(\hat a_j)$ of $\hat a_j$, written as, for example, $\times1.4$.

The fraction
\begin{equation}
\kappa_j=1-\sdev(\hat a_j)^2/\sigma_j^2
\label{eq:told}
\end{equation}
is the part of the prior variance of parameter $j$ that the shots remove.
A value of 0 means that the shots give no information on the parameter, and a value of 1 means that the shots fix it.
We call a parameter constrained when $\kappa_j\ge0.5$, that is, when the shots tell at least as much about it as its prior does.

\end{document}